\documentclass[pdflatex,sn-nature]{sn-jnl}
\usepackage[T1]{fontenc}
\usepackage[utf8]{inputenc}
\usepackage{graphicx}
\usepackage{bm}
\usepackage{booktabs}
\usepackage{multirow}%
\usepackage{amsmath,amssymb,amsfonts}%
\usepackage{amsthm}%
\usepackage{mathrsfs}%
\usepackage[title]{appendix}%
\usepackage{xcolor}%
\usepackage{textcomp}%
\usepackage{manyfoot}%
\usepackage{booktabs}%

\graphicspath{{figures/}}
\hypersetup{
  pdftitle={Interface-enhanced orbital torque enables low-threshold spin Hall nano-oscillators},
  pdfauthor={Sambit Ghosh et al.}
}

\begin{document}

\title[Interface-enhanced orbital torque enables low-threshold spin Hall nano-oscillators]{Interface-enhanced orbital torque enables low-threshold spin Hall nano-oscillators}

\author*[1]{\fnm{Sambit} \sur{Ghosh}}\email{sambit.ghosh@physics.gu.se}
\equalcont{These authors contributed equally to this work.}
\author[1]{\fnm{Jong-Guk} \sur{Choi}}
\equalcont{These authors contributed equally to this work.}
\author[2,3]{\fnm{Daegeun} \sur{Jo}}
\author[1]{\fnm{Utkarsh} \sur{Shashank}}
\author[1,4]{\fnm{Rahul} \sur{Gupta}}
\author[1,5]{\fnm{Nilamani} \sur{Behera}}
\author[6]{\fnm{Lunjie} \sur{Zeng}}
\author[6]{\fnm{Andrew B.} \sur{Yankovich}}
\author[1,7,8,9]{\fnm{Akash} \sur{Kumar}}
\author[6]{\fnm{Eva} \sur{Olsson}}
\author[2,3]{\fnm{Peter M.} \sur{Oppeneer}}
\author*[1,8,9]{\fnm{Johan} \sur{{\AA}kerman}}\email{johan.akerman@physics.gu.se}

\affil[1]{\orgdiv{Department of Physics}, \orgname{University of Gothenburg},
  %\orgaddress{\street{Fysikgr\"and 3}, \postcode{412 96}, 
  \city{Gothenburg},
  \country{Sweden}}
\affil[2]{\orgdiv{Department of Physics and Astronomy}, \orgname{Uppsala University},
  %\orgaddress{\street{Fysikgr\"and 3}, \postcode{412 96}, 
  \city{Uppsala},
  \country{Sweden}}
\affil[3]{\orgname{Wallenberg Initiative Materials Science for Sustainability (WISE)}
  %\orgaddress{\street{Fysikgr\"and 3}, \postcode{412 96}, 
  \city{Uppsala},
  \country{Sweden}}
\affil[4]{
\orgdiv{Department of Physics}, 
\orgname{Indian Institute of Technology (Indian School of Mines) Dhanbad}, 
\city{Dhanbad}, 
%\poostcode{826004}, 
\country{India}}
\affil[5]{\orgdiv{Department of Physics, School of Basic Sciences}, \orgname{Indian Institute of Technology Bhubaneswar},
\city{Jatani},
\country{India}}
\affil[6]{\orgdiv{Department of Physics and Astronomy}, \orgname{Chalmers University of Technology},
  %\orgaddress{\street{Fysikgr\"and 3}, \postcode{412 96}, 
  \city{Gothenburg},
  \country{Sweden}}
\affil[7]{\orgdiv{Centre for Interdisciplinary and Convergent Technologies}, \orgname{Indian Institute of Technology Kharagpur}, \orgaddress{\city{Kharagpur}, 
%\postcode{721302}, 
\country{India}}}
\affil[8]{\orgdiv{Center for Science and Innovation in Spintronics},
  \orgname{Tohoku University}, 
  %\orgaddress{\street{2-1-1 Katahira}, \postcode{980-8577},
  \city{Sendai},  \country{Japan}}
\affil[9]{\orgdiv{Research Institute of Electrical Communication},
  \orgname{Tohoku University}, 
  %\orgaddress{\street{2-1-1 Katahira},  \postcode{980-8577},
  \city{Sendai}, \country{Japan}}

\abstract{
Orbital angular momentum offers a route to current-induced magnetic torques in 3d transition metals with weak spin–orbit coupling, with interfaces providing additional pathways for angular-momentum generation and conversion. Here we investigate effective torque and microwave auto-oscillation in Mn/Pt/NiFe heterostructures. Independent variation of Mn and Pt thicknesses reveals a pronounced non-monotonic enhancement of the effective damping-like torque, peaking at approximately 7 nm Mn and 2.5 nm Pt. Structural characterization reveals Mn nanocrystallization and Mn/Pt interfacial disorder in the enhanced-torque regime, while first-principles calculations identify pronounced, spatially localized spin and orbital Edelstein responses at an ideal Mn/Pt interface. These findings suggest an active interfacial contribution beyond conventional bulk orbital-current transmission and conversion. The maximum torque coincides with the minimum absolute auto-oscillation threshold in the Mn-thickness series. In 40 nm nanoconstriction spin Hall nano-oscillators, the optimized heterostructure reduces the threshold current by 58\% from 865 to 366 \(\mu\)A and electrical threshold power by 66\% from 240 to 81 \(\mu\)W relative to Pt/NiFe reference devices, while sustaining oscillations near 10–11 GHz. These results highlight the active role of the Mn/Pt interface in generating current-induced orbital polarization and establish Mn/Pt/NiFe heterostructures as a platform for lower-power magnetic auto-oscillation.
}
\maketitle

\section*{Introduction}
Charge currents in heavy metals can generate transverse spin currents through the spin Hall effect and thereby exert spin–orbit torques (SOT) on an adjacent ferromagnet \cite{hirsch_spin_1999,miron_perpendicular_2011,liu_spin-torque_2012,manchon_current-induced_2019,dieny_opportunities_2020,demasius_enhanced_2016,takeuchi_spin-orbit_2018, kumar_large_2018, vudya_sethu_optimization_2021}.
In this context, orbital angular momentum (OAM) provides an additional pathway for electrically manipulating magnetization. The prediction of large orbital Hall conductivities in 3d transition metals, despite their relatively weak spin–orbit coupling (SOC)\cite{tanaka_intrinsic_2008, kontani_giant_2009, go_intrinsic_2018, jo_gigantic_2018, salemi_first-principles_2022}, has opened a route to current-induced SOTs through OAM generation and subsequent orbital-to-spin conversion \cite{ding_harnessing_2020, lee_efficient_2021, sala_giant_2022, sala_orbital_2023, gupta_harnessing_2025-1, zhou_orbital_2025, kang_orbital_2026,  costa_dominance_2025-1, ko_electron_2026, fedel_efficient_2026, biagi_orbital_2026-1}. 
Much of this effort has been guided by the bulk orbital Hall effect (OHE), in which an electric field generates a transverse orbital-current response\cite{tanaka_intrinsic_2008, kontani_giant_2009, go_intrinsic_2018, jo_gigantic_2018}. Recent theoretical discussions have also emphasized that bulk orbital-current responses, angular-momentum transport, and local orbital accumulation are distinct quantities, complicating the interpretation of experimentally observed orbital signals \cite{liao_long-range_2026}. 
At inversion-asymmetric interfaces, the orbital Rashba–Edelstein effect (OREE) provides a further route to generating nonequilibrium orbital polarization locally \cite{salemi_orbitally_2019-1, go_orbital_2021}. 
Interfaces may therefore participate actively in angular-momentum generation, in addition to mediating the transmission and conversion of bulk-generated orbital currents. Such interfacial effects have been primarily investigated at
metal/oxide interfaces, particularly those involving oxidized Cu \cite{an_spintorque_2016,okano_nonreciprocal_2019,kageyama_spin-orbit_2019,ding_harnessing_2020,kim_nontrivial_2021, li_oxidation-tuned_2025,gao_nonlocal_2025,ko_giant_2026, schmitt_orbital_2026}. 

These roles are closely connected in heterostructures comprising a 3d transition-metal orbital source and a strong-SOC conversion layer\cite{ding_harnessing_2020, lee_efficient_2021, gupta_harnessing_2025-1, biagi_orbital_2026-1}. 
While the conversion layer can convert an incident orbital current into a spin response capable of exerting magnetic torque, it can also generate its own spin Hall current and support local spin and orbital Edelstein responses at the source–converter interface. 
The resulting torque consequently depends on the complete heterostructure, including both bulk and interfacial contributions, as well as the efficiencies of angular momentum conversion and transmission. 
This is particularly important when the source microstructure and interface evolve together with film thickness, such that a thickness-dependent torque cannot be assigned uniquely to bulk orbital transport. 
Establishing how the net effective torque depends on both the source and conversion layers is an important step toward realizing the torque-generating potential of 3d transition metals.

Spin Hall nano-oscillators (SHNOs) are particularly relevant in this context because sustained microwave auto-oscillations require a current-induced anti-damping torque to compensate for magnetic damping 
\cite{demidov_nanoconstriction-based_2014, duan_nanowire_2014, dvornik_origin_2018}. 
Their auto-oscillation threshold therefore provides a device-level indicator of how effectively an applied current drives magnetic dynamics. 
Reducing the threshold current is of interest for computing architectures based on networks of coupled SHNOs 
\cite{fulara_giant_2020, choi_voltage-driven_2022, awad_long-range_2017, zahedinejad_two-dimensional_2020, kumar_spin-wave-mediated_2025, behera_nanosecond_2026, behera_energy-efficient_2022, behera_ultralow_2024}, 
where continuous electrical driving contributes to power consumption and Joule heating can perturb oscillation characteristics, including frequency and linewidth \cite{behera_energy-efficient_2022, behera_ultralow_2024}.
Alongside the use of low-damping magnetic materials, enhancing the effective torque efficiency offers a route toward this goal\cite{slavini_approximate_2005,dvornik_origin_2018}.
Examples of torque enhancement in SHNOs include alloying efficient spin current sources with each other (W-Ta) \cite{behera_energy-efficient_2022} or with orbital current sources (Pt-Cr)\cite{shashank_spin-orbital_2026}.

Here, we show an enhanced torque generation through interfacial orbital contributions and the the first demonstration of its application towards driving magnetic auto-oscillations in Mn/Pt/NiFe heterostructures, with Mn serving as a 3d transition-metal orbital source and Pt as a strong-SOC conversion layer.
Analysis of independent Mn- and Pt-thickness series reveals an effective damping-like torque conductivity that exceeds the response accounted for by the Pt spin Hall contribution and the fitted bulk Mn orbital contribution, providing experimental evidence that the Mn/Pt interface itself contributes to torque generation. 
First-principles calculations for an ideal Mn/Pt interface identify pronounced interfacial spin and orbital Edelstein responses, providing a microscopic basis for an additional torque contribution associated with interfacial angular-momentum generation. 
A further torque enhancement occurs in the thickness regime where Mn nanocrystallization and Mn/Pt interfacial disorder are observed, with the effective damping-like torque efficiency reaching approximately 0.37 at 7 nm Mn and 2.5 nm Pt. 
This maximum coincides with the minimum absolute auto-oscillation threshold in the Mn-thickness series. 
For 40 nm nanoconstriction SHNOs, the optimized heterostructure reduces the threshold current from 865 to 366 \(\mu\)A and the electrical threshold power from 240 to 81 \(\mu\)W relative to Pt(5 nm)/NiFe(5 nm), while sustaining oscillations near 10–11 GHz. 
These results highlight the Mn/Pt interface as an active element in orbital torque generation and demonstrate the potential of interfacial orbital responses for driving magnetic auto-oscillations at reduced electrical power.

\section*{Results}
\subsection*{Material design and characterization}

\begin{figure}[!htbp]
\centering
\includegraphics[width=\textwidth]{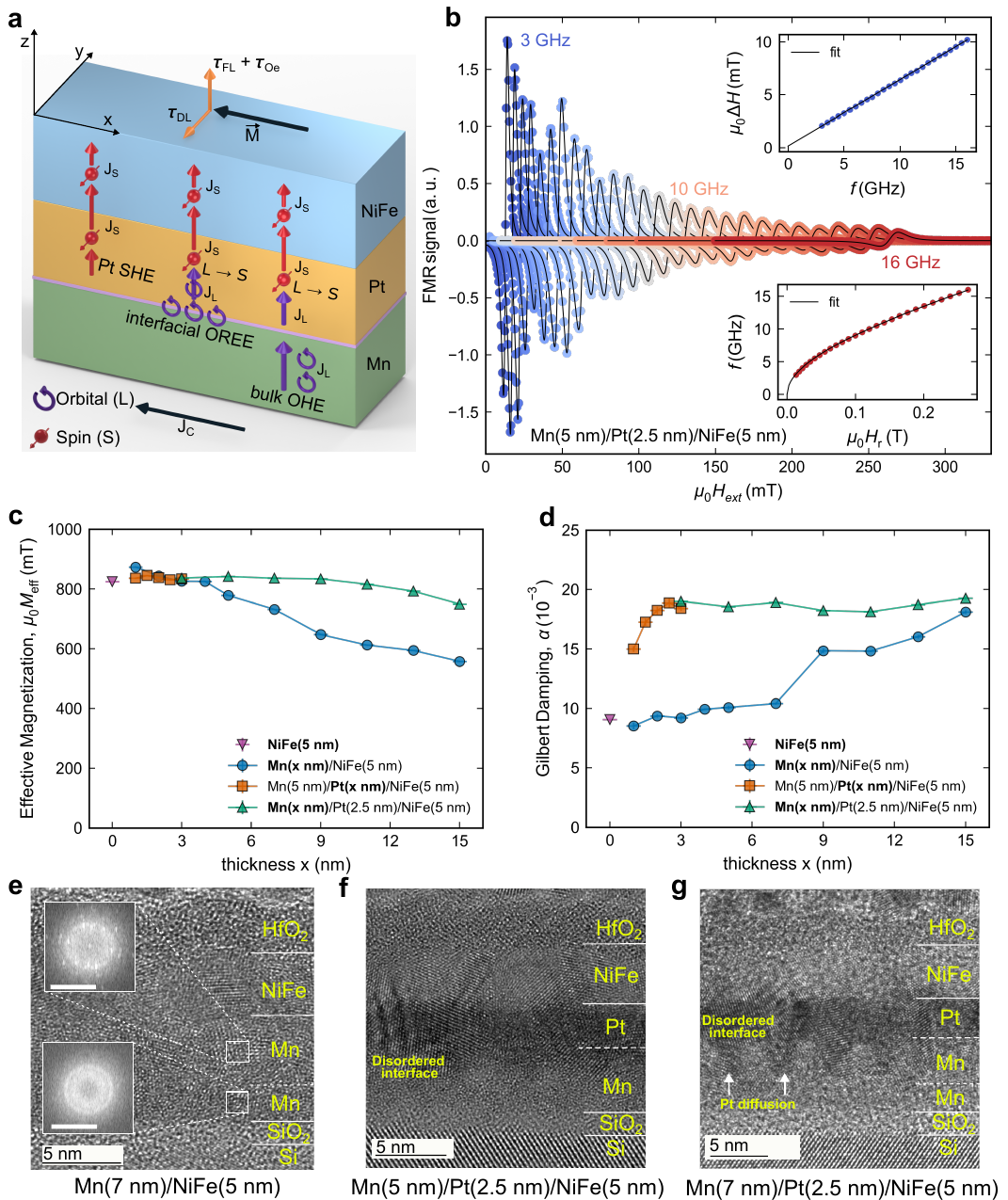}
\caption{\textbf{Mn/Pt/NiFe orbital-torque platform and magnetic properties.}
\textbf{a}, Schematic of the spin and angular-momentum pathways in the trilayer. 
A charge-current density \(J_{\mathrm{C}}\) can generate orbital angular momentum \(J_{\mathrm{L}}\) in Mn through the bulk orbital Hall effect and at the Mn/Pt interface through the orbital Rashba--Edelstein effect. 
Pt provides orbital-to-spin conversion and a conventional spin Hall contribution, and NiFe receives the resulting spin-current density \(J_{\mathrm{S}}\).
Here, \(J_{\mathrm{L}}\) denotes orbital-current density; \(\tau_{\mathrm{DL}}\), \(\tau_{\mathrm{FL}}\) and \(\tau_{\mathrm{Oe}}\) denote damping-like, field-like and Oersted-field torques, respectively. 
\textbf{b}, Field-swept FMR spectra of Mn(5 nm)/Pt(2.5 nm)/NiFe(5 nm) measured from 3 to 16 GHz; spectra are vertically offset for clarity. 
The upper inset shows the half-width at half-maximum \(\mu_0\Delta H\) versus frequency with a linear fit, and the lower inset shows the resonance frequency versus \(\mu_0H_{\mathrm{r}}\) with a Kittel fit.
\textbf{c,d}, Effective magnetization \(\mu_0M_{\mathrm{eff}}\) (\textbf{c}) and Gilbert damping \(\alpha\) (\textbf{d}) for Mn(\(x\))/NiFe(5 nm) (blue circles), Mn(5 nm)/Pt(\(x\))/NiFe(5 nm) (orange squares) and Mn(\(x\))/Pt(2.5 nm)/NiFe(5 nm) (green triangles). 
The NiFe(5 nm) control is shown by the inverted purple triangle.
\textbf{e-g}, shows the high-resolution TEM images of (\textbf{e}) Mn(7 nm)/NiFe(5 nm), (\textbf{f}) Mn(5 nm)/Pt(2.5 nm)/NiFe(5 nm) and (\textbf{g}) Mn(7 nm)/Pt(2.5 nm)/NiFe(5 nm) thin films showing difference between the Mn/NiFe and Mn/Pt interfaces. 
Upper and lower insets from (\textbf{e}) show the FFT patterns from two regions in the Mn film. 
The scale bar in the insets is 10 1/nm.
}
\label{fig1}
\end{figure}

Figure~\ref{fig1}a illustrates the working picture of the trilayer. 
A longitudinal charge current \(J_{\mathrm{C}}\) flows through the complete metallic stack.
Bulk OHE in Mn generates a transverse orbital current \(J_{\mathrm{L}}\).
The Mn/Pt interface can act as an additional source of angular momentum, rather than merely transmitting OAM generated in bulk Mn.
OAM generated by the OHE and OREE can contribute to magnetic torques through enhanced orbital-to-spin conversion in Pt. 
Pt also generates a conventional spin Hall current.
The measured torque is therefore the net effective response of the complete stack rather than an intrinsic property of Mn or Pt alone.
We use \(J_{\mathrm{L}}\) to represent the orbital-current density and \(\tau_{\mathrm{DL}}\), \(\tau_{\mathrm{FL}}\) and \(\tau_{\mathrm{Oe}}\) to describe the damping-like, field-like and Oersted-field torques, respectively.

We prepared three systematic series while keeping the NiFe thickness fixed at 5 nm: Mn(\(t_{\mathrm{Mn}}\))/NiFe(5 nm), Mn(5 nm)/Pt(\(t_{\mathrm{Pt}}\))/NiFe(5 nm), and
Mn(\(t_{\mathrm{Mn}}\))/Pt(2.5 nm)/NiFe(5 nm). 
Figure~\ref{fig1}b shows representative field-swept ferromagnetic resonance (FMR) spectra from the Mn(5 nm)/Pt(2.5 nm)/NiFe(5 nm) stack between 3 and 16 GHz. 
The linear linewidth-frequency relation yields the Gilbert damping \(\alpha\) shown in the upper inset, and the Kittel dispersion yields the effective magnetization \(M_{\mathrm{eff}}\) shown in the lower inset where the frequency is plotted against the resonance field \(\mu_{\mathrm{0}}H_{\mathrm{r}}\).

The Mn/NiFe bilayers exhibit a pronounced reduction in \(\mu_0M_{\mathrm{eff}}\), from approximately 870 mT at 1 nm Mn to 560 mT at
15 nm Mn, with the strongest change above 5 nm (Fig.~\ref{fig1}c). 
Their damping increases over the same thickness interval, from about \(8.5\times10^{-3}\) to \(18\times10^{-3}\) (Fig.~\ref{fig1}d). 
The concurrent change in damping indicates a change in the growth-dependent Mn/NiFe response above approximately 5 nm Mn. 
By contrast, both Pt-containing series retain a substantially more uniform magnetic response. 
The Pt-thickness series remains near \(\mu_0M_{\mathrm{eff}}=820\)--840 mT, while the Mn-thickness trilayer series changes only gradually from approximately 830 to 740 mT. 
Their damping lies mainly between \(15\times10^{-3}\) and \(19\times10^{-3}\). 
The relative stability of \(M_{\mathrm{eff}}\) and \(\alpha\) in the trilayers is important: the large torque variations described below cannot be explained by a correspondingly large change in the static magnetic properties of NiFe. 

Grazing-incidence X-ray diffraction (GI-XRD) measurements were performed on some selected stacks from the three series showing no resolved Mn Bragg reflection above the overlapping NiFe and Pt features, consistent with X-ray-amorphous or highly nano-crystalline Mn.
To further characterize the stacks, transmission electron microscopy (TEM) measurements were performed on the Mn(7 nm)/Pt(2.5 nm)/NiFe(5 nm), Mn(5 nm)/Pt(2.5 nm)/NiFe(5 nm) and Mn(7 nm)/NiFe(5 nm)(shown in Fig.~\ref{fig1} e-g).

When the Mn layer thickness is above 5 nm, the first 3 nm of Mn is amorphous; followed by a nanocrystalline phase with grains and grain boundaries. 
High resolution TEM (HRTEM) imaging of the Mn(7nm)/NiFe(5nm) and  Mn(7nm)/Pt(2.5nm)/NiFe(5nm)  directly shows the two different regions in the Mn growth. 
HRTEM images from the first Mn region in the two stacks show disordered contrast features that
resemble amorphous structure (Fig.~\ref{fig1}e and g). 
The FFT pattern from the image in this region consists of diffused rings, further demonstrating the amorphous structure (Fig.~\ref{fig1}e). 
The nano-crystalline nature of the second Mn region is evidenced by the lattice fringes of the nano-crystals in the HRTEM images and distinct spots in the corresponding FFT pattern (Fig. ~\ref{fig1}e). 
In contrast, for the Mn(5 nm)/Pt(2.5 nm)/NiFe(5nm) stack, the Mn layer shows homogeneous and predominantly amorphous structure throughout the entire thickness of Mn. 
Furthermore, both HRTEM imaging and STEM-EDXS mapping reveal a disordered nature of the Mn/Pt and Mn/NiFe interfaces. 
The interface disorder is manifested by the nanoscale interface roughness and elemental intermixing. 
There is disorder and inter-mixing at the interfaces between Mn and Pt for Mn layer up to 5 nm. Moreover, when the thickness of the Mn layer is larger than 5 nm, the nano-crystalline nature of Mn at the interfaces facilitates the diffusion of Pt through grain boundaries and until the amorphous Mn region. 
The Pt diffusion further enhances the structural disorder at the Mn/Pt interface. 
This change in disorder is crucial for the enhancement of the SOTs shown in the next section.

\subsection*{Pt-assisted enhancement of the damping-like torque}

\begin{figure}[hbt!]
\centering
\includegraphics[width=\textwidth]{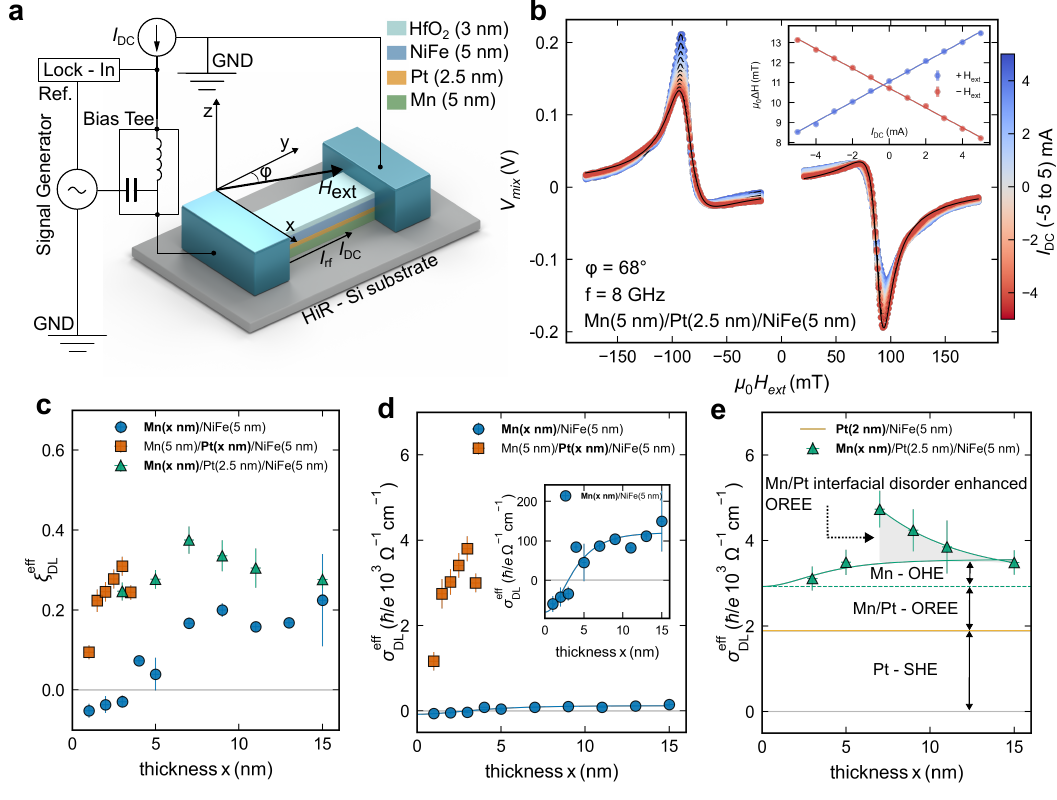}
\caption{\textbf{Pt-assisted enhancement of the effective damping-like torque.}
\textbf{a}, Direct-current-biased ST-FMR device and measurement circuit. A bias tee combines the radio-frequency current \(I_{\mathrm{rf}}\) and direct current \(I_{\mathrm{DC}}\); the rectified mixing voltage \(V_{\mathrm{mix}}\) is detected using lock-in amplification. 
\textbf{b}, Field-swept \(V_{\mathrm{mix}}\) for Mn(5 nm)/Pt(2.5 nm)/NiFe(5 nm) at 8 GHz and \(\varphi=68^\circ\), with \(I_{\mathrm{DC}}\) varied from \(-5\) to \(+5\) mA. 
The inset shows the fitted half-width at half-maximum \(\mu_0\Delta H\) versus current at positive and negative resonance fields; solid lines are linear fits. 
\textbf{c}, Effective damping-like torque efficiency \(\xi_{\mathrm{DL}}^{\mathrm{eff}}\) for Mn(\(x\))/NiFe(5 nm) (blue circles), Mn(5 nm)/Pt(\(x\))/NiFe(5 nm) (orange squares) and Mn(\(x\))/Pt(2.5 nm)/NiFe(5 nm) (green triangles). 
\textbf{d}, Corresponding effective damping-like torque conductivity \(\sigma_{\mathrm{DL}}^{\mathrm{eff}}\), reported in units of \(10^{3}(\hbar/e)\,\Omega^{-1}\,\mathrm{cm}^{-1}\) for Mn(\(x\))/NiFe(5 nm) (blue circles) and Mn(5 nm)/Pt(\(x\))/NiFe(5 nm) series. 
Inset: Enlarged view of the Mn/NiFe series and corresponding fit (solid line).
\textbf{e}, shows the \(\sigma_{\mathrm{DL}}^{\mathrm{eff}}\) for the Mn(\(x\))/Pt(2.5 nm)/NiFe(5 nm) series along with the reference horizontal line of Pt(2 nm)/NiFe(5 nm) in yellow. 
Here, the different torque contributors are highlighted with horizontal guides and gray shading.
}
\label{fig2}
\end{figure}

We quantified the damping-like torque using DC-biased spin torque-ferromagnetic resonance (ST-FMR) in 4-\(\mu\)m-wide bars (Fig.~\ref{fig2}a). 
An 8-GHz radio-frequency current \(I_{\mathrm{rf}}\) excites the resonance while a direct current \(I_{\mathrm{DC}}\) between \(-5\) and \(+5\) mA modifies the effective damping.
The external field is applied at an in-plane angle \(\varphi=68^\circ\) to the current. 
In the representative trilayer, the positive- and negative-field resonances broaden with opposite current polarity (Fig.~\ref{fig2}b). 
The current dependence of the extracted half-width at half-maximum, \(\mu_0\Delta H\), is shown in the inset for both resonance-field polarities, with solid lines representing linear fits to the data.

In order to calculate the damping-like torque, Mn and Pt resistivity from the three series were extracted. 
This was performed by the linear fitting of the ST-FMR device conductance,  \(1/R_{\mathrm{device}}\), versus the thickness of the varied layer.
In the Pt-thickness trilayer series, the extracted Pt resistivity is 39.6 \(\mu\Omega\,\mathrm{cm}\).
For the Mn-thickness trilayer series and the Mn/NiFe bilayer series, we observed a change in the conductance vs thickness slopes after 5 nm of Mn thickness. 
In the Mn/NiFe bilayer series, the slope changes above 5 nm: the extracted Mn resistivity is approximately 433 \(\mu\Omega\,\mathrm{cm}\) for 1--5 nm and 965 \(\mu\Omega\,\mathrm{cm}\) for the thicker regime. 
For the Mn-thickness trilayer series, the Mn resistivity increases from approximately 131 \(\mu\Omega\,\mathrm{cm}\) at 3--5 nm to 288.6 \(\mu\Omega\,\mathrm{cm}\) at 7--15 nm. 
The change of the resistivity after 5 nm is consistent with the micro-structural change of Mn observed through GI-XRD and TEM analysis. 

Because current flows through Mn, Pt and NiFe, and because torques can originate from bulk Mn, bulk Pt and their interfaces, the resulting \(\xi_{\mathrm{DL}}^{\mathrm{eff}}\) is an effective, spin-current-equivalent damping-like torque efficiency for the complete stack, not an intrinsic spin Hall angle of Mn or Pt.
The normalization is defined in Methods (Section on STFMR).
The Mn/NiFe series has a small negative efficiency for Mn thicknesses up to 3 nm, followed by a sign reversal and a gradual increase to approximately 0.25 at 15 nm (Fig.~\ref{fig2}c). 
The positive torque contribution grows with increasing Mn thickness, consistent with the positive bulk orbital Hall conductivity (OHC) reported for Mn\cite{sala_giant_2022}.

Inserting Pt produces a much larger response.
At fixed 5-nm Mn, \(\xi_{\mathrm{DL}}^{\mathrm{eff}}\) rises rapidly with Pt thickness and reaches approximately 0.31 at 2.5--3 nm Pt.
The Pt-thickness dependence includes the growth of the conventional Pt spin Hall contribution, Pt-mediated orbital-to-spin conversion, and thickness-dependent transmission. 
At fixed 2.5-nm Pt, increasing the Mn thickness produces a maximum \(\xi_{\mathrm{DL}}^{\mathrm{eff}}\simeq0.37\) at 7 nm, followed by a gradual decrease to approximately 0.28 at 15 nm.

The torque maximum near 7 nm Mn occurs in the thickness regime where Mn nanocrystallization and structural disorder at the Mn/Pt interface are observed, motivating a closer examination of the bulk and interfacial contributions to the effective torque. For both trilayer series, Pt is used as the nominal source layer for normalization: 
\(G_{\mathrm{src}}=G_{\mathrm{Pt}}\),
\(t_{\mathrm{src}}=t_{\mathrm{Pt}}\),
\(\rho_{\mathrm{src}}=\rho_{\mathrm{Pt}}\), and
\(\sigma_{\mathrm{src}}=\sigma_{\mathrm{Pt}}\). 
Mn nevertheless remains in \(G_{\mathrm{tot}}\) and therefore in the Pt current-partition correction. 

To compare the thickness series on a conductivity scale, we define the effective damping-like torque conductivity
\begin{equation}
    \sigma_{\mathrm{DL}}^{\mathrm{eff}}
    =\frac{\hbar}{2e}\,\xi_{\mathrm{DL}}^{\mathrm{eff}}
    \sigma_{\mathrm{src}}
\end{equation}
For the two trilayer series, \(\sigma_{\mathrm{src}}=\sigma_{\mathrm{Pt}}\); for Mn/NiFe, \(\sigma_{\mathrm{src}}=\sigma_{\mathrm{Mn}}\).
The Mn/NiFe series shown in Fig.~\ref{fig2}d evolves from approximately -60 to 150 \((\hbar/e)\,\Omega^{-1}\,\mathrm{cm}^{-1}\) as the Mn thickness increases from 1 to 15 nm.
To quantify this thickness dependence, we fit the data to 
 \(\sigma_{\mathrm{DL}}^{\mathrm{eff}} =\frac{2e}{\hbar}\,\sigma_{\mathrm{DL}}[1-\mathrm{sech}(t_{\mathrm{Mn}}/\lambda_{\mathrm{Mn}})] \,+\,\mathrm{A}\) \cite{nguyen_spin_2016}, where \(\lambda_{\mathrm{Mn}}\) is the effective characteristic length of Mn and A is a constant. 
The fit yields \(\lambda_{\mathrm{Mn}} = 2.73 \pm 0.69\) nm for Mn. 
The measured torque conductivities for the Mn/NiFe series (Fig.~\ref{fig2}d) are comparable in magnitude to those previously reported for Mn thin films, approximately \(100\,(\hbar/e)\,\Omega^{-1}\,\mathrm{cm}^{-1}\) or less\cite{sala_orbital_2023, zhou_orbital_2025, kang_orbital_2026}.
In contrast, the Pt-thickness series reaches a maximum \(\sigma_{\mathrm{DL}}^{\mathrm{eff}}\) of approximately \(3.8\times10^{3}\,(\hbar/e)\,\Omega^{-1}\,\mathrm{cm}^{-1}\), representing a more than 25-fold enhancement over the maximum value obtained for the Mn/NiFe series.

Figure ~\ref{fig2}e shows the \(\sigma_{\mathrm{DL}}^{\mathrm{eff}}\) of the Mn-thickness series at a fixed Pt thickness of 2.5 nm. 
The Pt(2 nm)/NiFe(5 nm) reference shown with a yellow line exhibits a torque conductivity of approximately \(1.8\times10^{3}\,(\hbar/e)\,\Omega^{-1}\, \mathrm{cm}^{-1}\), consistent with the predicted spin Hall conductivity of Pt \cite{salemi_first-principles_2022}.
To examine the Mn-thickness dependence, we fit the data at 3, 5 and 15 nm Mn using the characteristic length extracted from the Mn/NiFe bilayer series (Fig. ~\ref{fig2}d). The fit yields an extrapolated offset of approximately \(3\times10^{3}\,(\hbar/e)\,\Omega^{-1}\, \mathrm{cm}^{-1}\), substantially above the Pt/NiFe reference. 
The difference between the extrapolated offset and the Pt/NiFe reference, approximately \(1.2\times10^3\,(\hbar/e)\,\Omega^{-1}\mathrm{cm}^{-1}\), is consistent with an additional interfacial torque contribution arising from the OREE at the Mn/Pt interface.
Notably, at a Mn thickness of 3 nm, the Mn/Pt/NiFe trilayer exhibits a large positive torque conductivity, whereas the Mn/NiFe bilayer shows a negative value (Fig.~\ref{fig2}d,e).
These observations suggest that the Mn/Pt interface may itself act as a source of orbital angular momentum, in addition to transmitting orbital currents generated in bulk Mn.

The measured conductivity exhibits a further enhancement above the fitted trend, reaching approximately \(4.7\times10^{3}\,(\hbar/e)\,\Omega^{-1}\, \mathrm{cm}^{-1}\) at 7 nm Mn. 
This additional enhancement occurs in the thickness regime where Mn nanocrystallization and structural disorder at the Mn/Pt interface are observed, as shown in Fig.~\ref{fig1}g.
This correlation suggests that interfacial disorder may further enhance the OREE at the Mn/Pt interface.
The microscopic origin of the interfacial OREE is further examined through first-principles calculations in the Discussion.
For Mn thicknesses from 7 to 15 nm, the conductivity decreases and is fitted with an exponential decay function.

\subsection*{Current-driven auto-oscillations in Mn/Pt/NiFe}

\begin{figure}[hbt!]
\centering
\includegraphics[width=\textwidth]{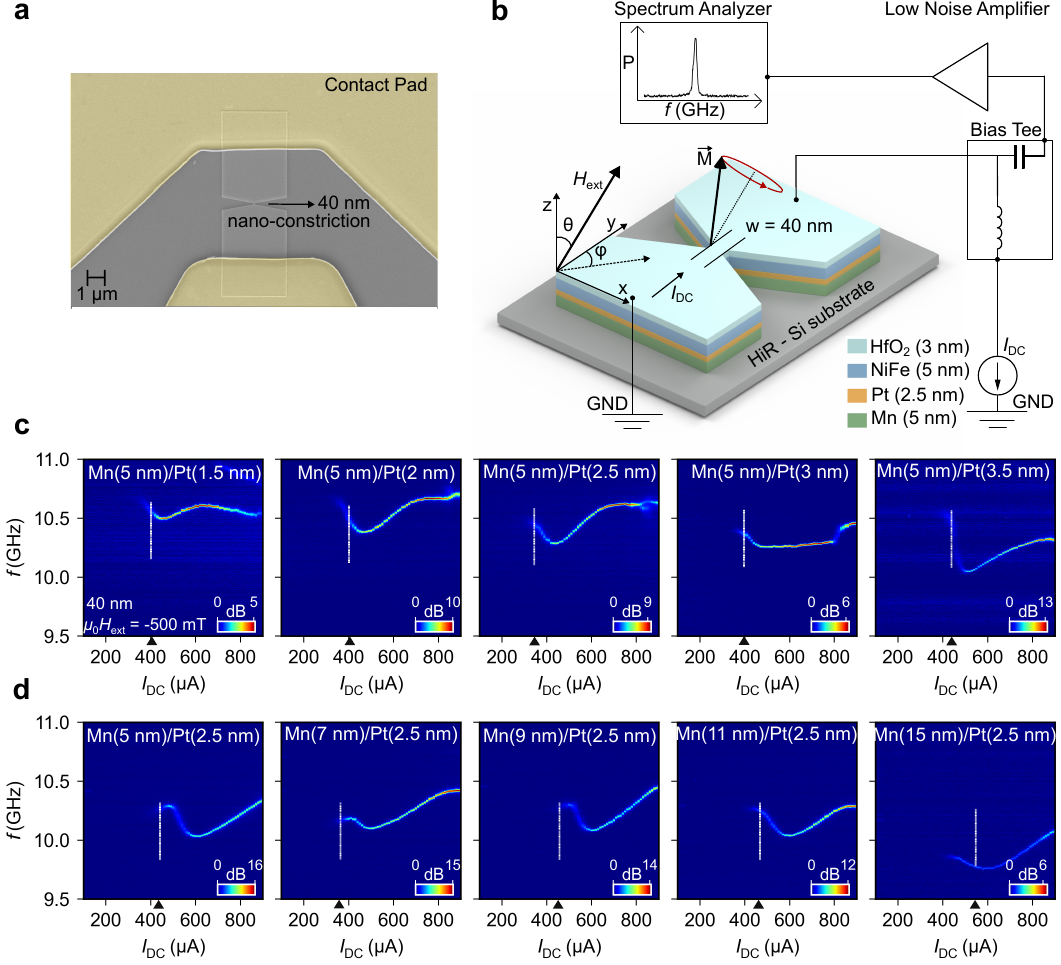}
\caption{\textbf{Current-driven auto-oscillations in Mn/Pt/NiFe SHNOs.}
\textbf{a,} False-colour scanning electron micrograph of a nominally 40-nm-wide bow-tie nanoconstriction. 
Contact-pad regions are shown in yellow. Scale bar, $1\,\mu\mathrm{m}$. 
\textbf{b,} Schematic of the multilayer device and microwave measurement circuit. 
A direct current $I_{\mathrm{DC}}$ is applied through the bias tee, and the microwave signal generated by the nanoconstriction is routed through a low-noise amplifier to a spectrum analyser. 
The red arrow illustrates magnetization precession. The applied-field polar angle $\theta$ is measured from the film normal, and the azimuthal angle $\varphi$ is measured in the film plane from the current direction. 
\textbf{c,} Current-dependent spectral-power maps for Mn(5 nm)/Pt($t_{\mathrm{Pt}}$)/NiFe(5 nm), with $t_{\mathrm{Pt}} = 1.5,\ 2,\ 2.5,\ 3,$ and $3.5\,\mathrm{nm}$, from left to right. 
\textbf{d,} Corresponding maps for Mn($t_{\mathrm{Mn}}$)/Pt(2.5 nm)/NiFe(5 nm), with $t_{\mathrm{Mn}} = 5,\ 7,\ 9,\ 11,$ and $15\,\mathrm{nm}$, from left to right. 
All maps were measured on nominally 40-nm-wide nanoconstrictions at $\mu_0 H_{\mathrm{ext}} = -500\,\mathrm{mT}$, $\theta = 70^\circ$, and $\varphi = 68^\circ \pm 2^\circ$. 
Black triangles below the current axes indicate the threshold currents, $I_{\mathrm{th,stack}}$; white vertical guides mark the corresponding current positions within the maps. 
Each colour bar reports spectral power relative to the local noise floor in decibels and is scaled independently. 
}
\label{fig3}
\end{figure}

We next patterned the trilayers into bow-tie nanoconstrictions with nominal widths of 40, 80, 120 and 150 nm. 
Figure~\ref{fig3}a shows a scanning electron micrograph of a 40-nm device. 
The constriction concentrates the direct current and the associated damping-like torque, while the time-dependent magnetoresistance converts the magnetization precession into a microwave voltage. 
The signal is separated from the direct-current path by a bias tee, amplified, and measured using a spectrum analyser (Fig.~\ref{fig3}b).

Figures~\ref{fig3}c,d show the current-dependent spectral power relative to the measured noise floor for representative 40-nm devices at \(\mu_0H_{\mathrm{ext}}=-500\) mT, polar angle \(\theta=70^\circ\) from the film normal, and azimuthal angle \(\varphi=68^\circ\pm2^\circ\) from the current direction. 
Auto-oscillations are observed across both trilayer series, with dominant modes between approximately 10 and 11 GHz. 
The spectra generally exhibit an initial redshift followed by a blueshift at higher current. 
Such non-monotonic dispersion is consistent with a current-driven redistribution of localized nanoconstriction modes and with competing nonlinear, Oersted-field and thermal frequency shifts\cite{dvornik_origin_2018,fulara_giant_2020}. 
The data establish robust auto-oscillation throughout a broad Pt- and Mn-thickness range.
We performed additional measurements to determine the auto-oscillation linewidths and the corresponding quality factors (\(Q\)).
Control measurements on Pt/NiFe devices with Pt thicknesses of 1.5 and 3 nm yielded substantially weaker microwave emission, motivating the use of Pt(5 nm)/NiFe(5 nm) as the principal reference.

\subsection*{Reduction of the auto-oscillation threshold}

For each device, we integrated the spectral power around the auto-oscillation mode and extracted the threshold current \(I_{\mathrm{th}}\) by linearly extrapolating the inverse integrated power to zero, following nonlinear auto-oscillator theory\cite{tiberkevich_microwave_2007}. 

\begin{figure}[hbt!]
\centering
\includegraphics[width=\textwidth]{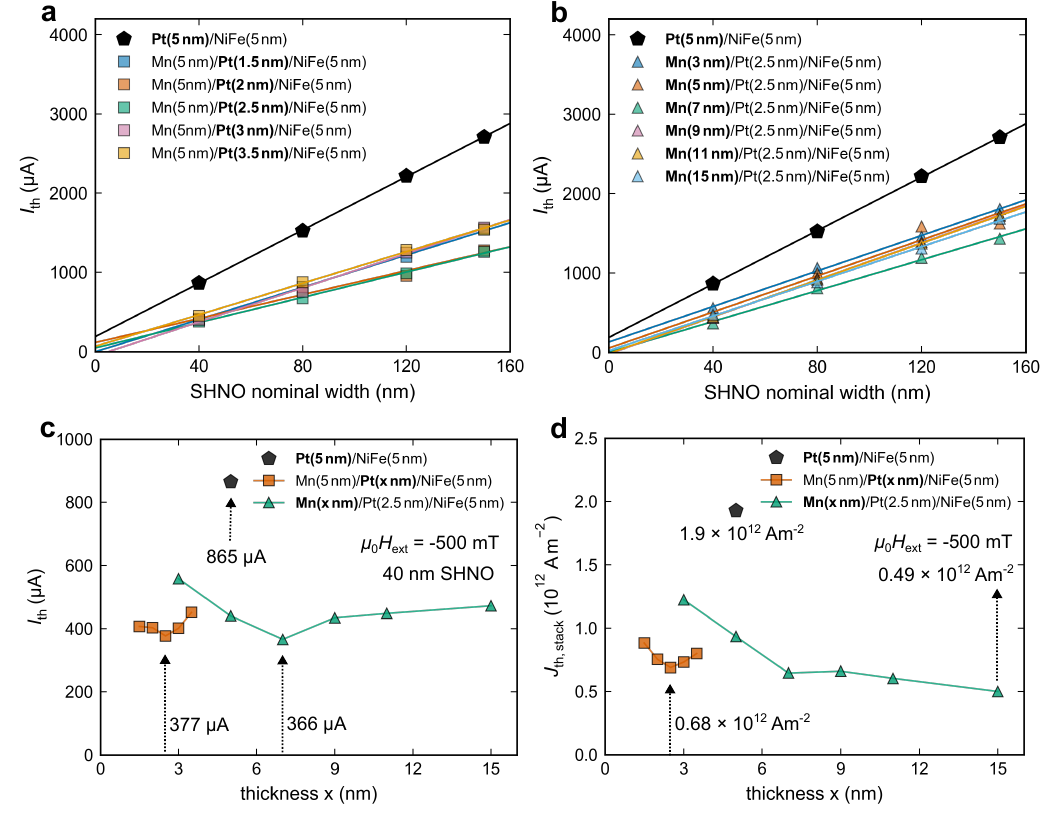}
\caption{\textbf{Disordered Mn/Pt interface suppresses the SHNO auto-oscillation threshold.} 
\textbf{a}, Threshold current \(I_{\mathrm{th}}\), extracted from the inverse integrated-power analysis, versus nominal nanoconstriction width for Mn(5 nm)/Pt(\(x\))/NiFe(5 nm) and the Pt(5 nm)/NiFe(5 nm) reference.
\textbf{b}, Corresponding width dependence for Mn(\(x\))/Pt(2.5 nm)/NiFe(5 nm). 
Solid lines in \textbf{a,b} are linear least-squares fits. \textbf{c}, \(I_{\mathrm{th}}\) for nominally 40-nm-wide devices versus Pt thickness (orange squares) and Mn thickness (green triangles); the black pentagon denotes Pt(5 nm)/NiFe(5 nm). The minima are 377 \(\mu\)A for Mn(5 nm)/Pt(2.5 nm)/NiFe(5 nm) and 366 \(\mu\)A for Mn(7 nm)/Pt(2.5 nm)/NiFe(5 nm), compared with 865 \(\mu\)A for the reference.
\textbf{d}, Full-stack-normalized threshold current density calculated from the fitted width slope as \(J_{\mathrm{th,stack}}=(\mathrm{d}I_{\mathrm{th}}/\mathrm{d}w)/ t_{\mathrm{stack}}\), where \(t_{\mathrm{stack}}\) is the total conducting
metal thickness. 
The minimum is \(0.49\times10^{12}\) A m\(^{-2}\) for Mn(15 nm)/Pt(2.5 nm)/NiFe(5 nm), compared with \(1.9\times10^{12}\) A m\(^{-2}\) for Pt(5 nm)/NiFe(5 nm). 
This geometrical normalization is not the current density of an individual layer. 
Measurements were performed at \(\mu_0H_{\mathrm{ext}}=-500\) mT. 
Connecting lines in \textbf{c,d} are guides to the eye.}
\label{fig4}
\end{figure}

In all material stacks, \(I_{\mathrm{th}}\) increases approximately linearly with nanoconstriction width (Fig.~\ref{fig4}a,b), consistent with an excitation threshold governed primarily by current density.

The absolute threshold current is substantially smaller in every Mn/Pt/NiFe trilayer than in the Pt(5 nm)/NiFe(5 nm) reference. For a 40-nm constriction, the reference requires 865 \(\mu\)A.
The minimum of the Pt-thickness series is 377 \(\mu\)A at 2.5 nm Pt, a 56\% reduction (Fig.~\ref{fig4}c). 
At fixed 2.5-nm Pt, the threshold reaches 366 \(\mu\)A at 7 nm Mn, a 58\% reduction, and then rises modestly for thicker Mn. 
The concurrence between this minimum and the torque maximum in Fig.~\ref{fig2}c supports a connection between the enhanced effective damping-like torque and lower-current auto-oscillation. 

We also determine a width-normalized threshold current density \(J_{\mathrm{th}}\) from the slope of \(I_{\mathrm{th}}\) versus constriction width divided by the full conducting stack thickness (Fig.~\ref{fig4}d). %(fits are shown in Supplementary Section~S10). 
It decreases from \(1.9\times10^{12}\) A m\(^{-2}\) in Pt/NiFe to \(0.68\times10^{12}\) A m\(^{-2}\) at 2.5 nm Pt in the Pt-thickness series.
The lowest value, \(0.49\times10^{12}\) A m\(^{-2}\), occurs at 15 nm Mn and is 74\% below the reference. 
Because this normalization includes the added Mn cross-section, it should be interpreted together with the absolute threshold current: the strongest torque-related reduction occurs near 7 nm Mn, whereas the continued decrease in \(J_{\mathrm{th}}\) at larger Mn thickness also reflects the increasing conducting cross-section. 
The trilayers also reduce the threshold input power relative to the Pt/NiFe reference.
We calculate \(P_{\mathrm{th}}=I_{\mathrm{th}}^{2}R\), where \(I_{\mathrm{th}}\) is the threshold current of the nominally 40-nm-wide SHNO and \(R\) is its measured device resistance. 
The extracted \(P_{\mathrm{th}}\) decreases from 240 \(\mu\)W for Pt(5 nm)/NiFe(5 nm) to 88 \(\mu\)W for Mn(5 nm)/Pt(2.5 nm)/NiFe(5 nm), a 63\% reduction. 
It reaches 81 \(\mu\)W for Mn(7 nm)/Pt(2.5 nm)/NiFe(5 nm), 66\% below the reference.

\section*{Discussion}\label{sec:discussion}

The effective damping-like torque conductivity of Mn/Pt/NiFe provides experimental evidence for an additional torque contribution associated with the Mn/Pt interface. Whereas the Pt(2 nm)/NiFe(5 nm) reference exhibits a torque conductivity of approximately \(1.8\times10^{3}\,(\hbar/e)\,\Omega^{-1}\, \mathrm{cm}^{-1}\), consistent with the predicted spin Hall conductivity of Pt \cite{salemi_first-principles_2022}, the Mn-thickness-dependent fit for Mn/Pt(2.5 nm)/NiFe yields an extrapolated offset of approximately \(3.0\times10^{3}\,(\hbar/e)\,\Omega^{-1}\, \mathrm{cm}^{-1}\) (Fig. \ref{fig2}e). 
Within this analysis, the excess remains after accounting for the fitted Mn-thickness-dependent contribution, indicating that the response cannot be explained solely by the conventional SHE in Pt and the bulk OHE contribution from Mn followed by orbital-to-spin conversion\cite{sala_giant_2022, sala_orbital_2023, kang_orbital_2026}. 
The Mn/Pt interface therefore plays an active role in torque generation, beyond transmitting and converting OAM generated in bulk Mn. In particular, the OREE provides a mechanism by which the interface itself can generate nonequilibrium OAM that contributes to magnetic torque.

\begin{figure}[hbt!]
\centering
\includegraphics[width=\textwidth]{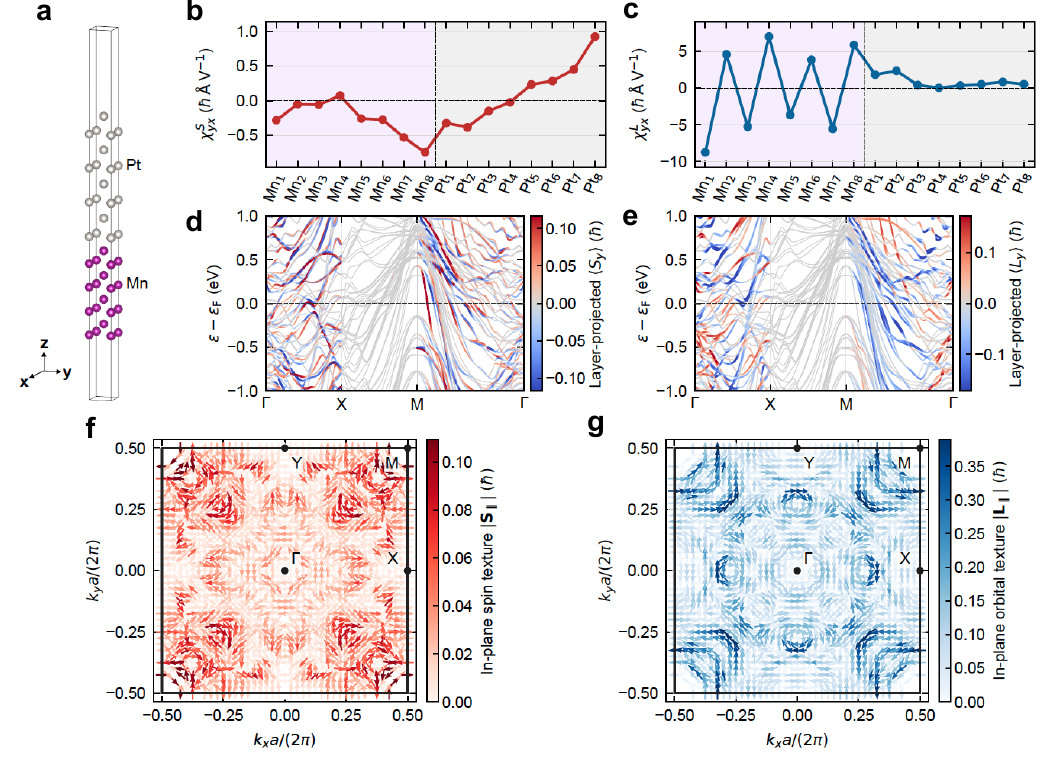}
\caption{\textbf{First-principles calculations for the spin and orbital Rashba effects in Mn/Pt.}
		\textbf{a}, Structure of the nonmagnetic Mn(8 monolayers)/Pt(8 monolayers) slab with fcc(001) stacking.
		\textbf{b,c}, Layer-resolved spin (\textbf{b}) and orbital (\textbf{c}) Edelstein coefficients, $\chi_{yx}^{S}$ and $\chi_{yx}^{L}$.
		\textbf{d,e}, Band structures coloured by $y$ components of the spin (\textbf{d}) and orbital angular momentum (\textbf{e}) expectation values projected onto the interfacial Mn$_8$ and Pt$_1$ layers. 
		\textbf{f,g}, In-plane spin (\textbf{f}) and orbital angular momentum (\textbf{g}) textures near the Fermi energy over the two-dimensional Brillouin zone. The textures are projected onto Mn$_8$ and Pt$_1$ and Gaussian weighted in energy with a width of 50~meV. The arrows indicate the in-plane orientations, and their colors represent the corresponding magnitudes.
	}
\label{fig5}
\end{figure}

To investigate possible interfacial angular momentum response, we performed first-principles calculations for Mn/Pt interface. The calculations employed a nonmagnetic fcc(001) slab consisting of eight monolayers each of Mn and Pt (Fig. \ref{fig5}a). The nonequilibrium spin and orbital angular momentum accumulations induced by an in-plane electric field \(E_x\) are expressed as \(\delta S_y=\chi_{yx}^{S}E_x\) and \(\delta L_y=\chi_{yx}^{L}E_x\), respectively. 
The layer-resolved Edelstein coefficients obtained from linear-response calculations reveal pronounced spin and orbital Rashba–Edelstein responses near the inversion-asymmetric Mn/Pt interface (Figs. \ref{fig5}b,c). The band structures projected onto the interfacial Mn8 and Pt1 layers exhibit momentum-dependent spin and orbital angular momentum expectation values (Figs. \ref{fig5}d,e). The corresponding angular momentum textures near the Fermi energy show chiral patterns characteristic of Rashba-like momentum locking, with a considerably stronger orbital texture than spin texture (Figs. \ref{fig5}f,g). 
These results suggest that the Mn/Pt interface may serve as an additional source of nonequilibrium spin and orbital angular momentum. 
When coupled to an adjacent ferromagnet, the resulting nonequilibrium spin and orbital polarizations can contribute to the spin-orbital and orbital torques 
\cite{devda_anatomy_2025, pezo_anatomy_2025}.

Beyond the interfacial contribution identified from the conductivity analysis, the torque conductivity increases further to \(4.7\times10^{3}\,(\hbar/e)\,\Omega^{-1}\, \mathrm{cm}^{-1}\) near 7 nm Mn. 
GI-XRD and resistivity measurements indicate the onset of Mn nanocrystallization above approximately 5 nm, while TEM reveals structural disorder at the Mn/Pt interface. The additional torque enhancement in this regime, together with the pronounced OREE calculated for the ideal Mn/Pt interface, further underscores the importance of the interfacial orbital response in torque generation.
These findings suggest that the local structure of the Mn/Pt interface offers an additional means of tuning the torque beyond the bulk Hall contributions, although the specific effect of disorder remains to be established.
The SHNO measurements demonstrate the functional relevance of the enhanced effective torque. The coincidence of the maximum torque and the minimum absolute auto-oscillation threshold near 7 nm Mn connects the independently measured damping-like torque to sustained nonlinear magnetization dynamics. 
The reduced electrical threshold power further demonstrates the potential of Mn/Pt-based torque-generating heterostructures for energy-efficient magnetic nano-oscillators.
Together, the experimental torque analysis and first-principles calculations support the Mn/Pt interface as an active source of angular momentum contributing to magnetic torque, rather than merely a boundary between an orbital source and a conversion layer. 
The further torque enhancement accompanying structural changes highlights the importance of the interfacial orbital response in real heterostructures. Mn/Pt/NiFe thus provides a metal-metal platform for exploiting interfacial orbital responses to drive sustained magnetic auto-oscillations at reduced electrical power.

\section*{Methods}

\subsection*{Film growth and stack design}
\label{Method:film-stack}

All layer thicknesses are given in nanometres, and the layer sequences are listed in their order of growth from the substrate. 
Films were deposited at room temperature on high-resistivity Si substrates using an Orion~8 magnetron sputtering system (AJA International) equipped with two interconnected sputtering chambers. 
The Mn layer of the Mn/NiFe bilayer series was deposited in the first chamber, whereas the Mn layers of both Mn/Pt/NiFe trilayer series were deposited in the second chamber. 
This chamber assignment is stated explicitly because chamber-dependent growth conditions can affect Mn resistivity and microstructure; absolute Mn resistivities from the bilayer and trilayer series are therefore not treated as a direct like-for-like comparison. 
Three principal sample series were prepared: \(\mathrm{Mn}(t_{\mathrm{Mn}})/\mathrm{NiFe}(5)\), \(\mathrm{Mn}(5)/\mathrm{Pt}(t_{\mathrm{Pt}})/\mathrm{NiFe}(5)\), and \(\mathrm{Mn}(t_{\mathrm{Mn}})/\mathrm{Pt}(2.5)/\mathrm{NiFe}(5)\). 
For the \(\mathrm{Mn}/\mathrm{NiFe}\) bilayer series, \(t_{\mathrm{Mn}} = 1, 2, 3, 4, 5, 7, 9, 11, 13,\) and \(15\,\mathrm{nm}\). 
For the Pt-thickness series, \(t_{\mathrm{Pt}} = 1, 1.5, 2, 2.5, 3,\) and \(3.5\,\mathrm{nm}\). 
For the Mn-thickness trilayer series, \(t_{\mathrm{Mn}} = 3, 5, 7, 9, 11, 13,\) and \(15\,\mathrm{nm}\). 
A \(\mathrm{Pt}(5)/\mathrm{NiFe}(5)\) bilayer was prepared as the reference sample. All films used for device fabrication were capped with \(3\,\mathrm{nm}\) of \(\mathrm{HfO_2}\).
Prior to deposition, the chamber was evacuated to a base pressure below \(5 \times 10^{-8}\,\mathrm{Torr}\) (\(6.7 \times 10^{-6}\,\mathrm{Pa}\)). 
During deposition, Ar was introduced as the sputtering gas, and the working pressure was maintained at \(3\,\mathrm{mTorr}\) (\(0.40\,\mathrm{Pa}\)). 
The Mn, Pt, and NiFe layers were deposited by DC magnetron sputtering using a sputtering power of \(50\,\mathrm{W}\) for each target. 
The \(\mathrm{HfO_2}\) capping layer was deposited by RF magnetron sputtering at \(150\,\mathrm{W}\). 
Thus, although all samples were grown in the same two-chamber Orion~8 platform, Mn for the \(\mathrm{Mn}(t_{\mathrm{Mn}})/\mathrm{NiFe}(5)\) bilayer series and Mn for the two trilayer series came from different sputtering chambers.

\subsection*{First-Principles calculations}\label{Method:first-principle-calculations}
First-principles calculations were performed within density functional theory using the Quantum ESPRESSO package~\cite{giannozzi_quantum_2009, giannozzi_advanced_2017}. 
The Perdew--Burke--Ernzerhof functional~\cite{perdew_generalized_1996} within the generalized gradient approximation was used for the exchange-correlation functional. 
The ionic potentials were described by fully relativistic projector augmented-wave pseudopotentials~\cite{kresse_ultrasoft_1999} from the pslibrary database~\cite{corso_pseudopotentials_2014}. 
Spin-orbit coupling was included self-consistently. The kinetic energy cutoff for the wave functions and the charge density cutoff were set to 80 Ry and 640 Ry, respectively. 
We constructed a nonmagnetic slab comprising eight Mn and eight Pt monolayers with fcc(001) stacking and approximately 15.8~\r{A} of vacuum. The in-plane lattice constant was fixed at $a_\mathrm{Mn}/\sqrt{2}$, with the experimental lattice constant $a_\mathrm{Mn} = 3.86$~\r{A} of fcc Mn~\cite{delbecq_electronic_1997}. 
All atoms were relaxed along the surface-normal direction until the forces were smaller than $10^{-4} \ \mathrm{Ry}/a_0$. 
For self-consistent calculations, a $12 \times 12 \times 1$ $\mathbf{k}$-point mesh was used. 

Maximally localized Wannier functions~\cite{souza_maximally_2001} were constructed using the Wannier90 code~\cite{pizzi_wannier90_2020}. 
The initial orbital projections were chosen as $s$ and $d$ orbitals for each Mn and Pt atom. 
The frozen energy window for disentanglement extended from the bottom of the valence bands to 3 eV above the Fermi level. 
The Hamiltonian ($\hat{H}$), spin ($\hat{\mathbf{S}}$), and orbital angular momentum ($\hat{\mathbf{L}}$) operators were represented in the Wannier basis for interpolation onto dense $\mathbf{k}$-point meshes. The OAM operator was defined in an atomic-like real-harmonic basis. 

For a layer $i$, the layer-projected spin or orbital angular momentum operator was defined as $\hat{\mathbf{X}}^{(i)} = (\hat{P}_i \hat{\mathbf{X}} + \hat{\mathbf{X}} \hat{P}_i)/2$, where $\hat{\mathbf{X}} = \hat{\mathbf{S}}$ or $\hat{\mathbf{L}}$, and $\hat{P}_i$ is the projection operator associated with layer $i$. The layer-resolved spin and orbital Edelstein coefficients were evaluated using the intraband linear-response expression~\cite{salemi_orbitally_2019-1}

\begin{equation}
	\chi_{yx}^{X,i}
	=
	\frac{e\hbar}{2N_{\mathbf{k}} \Gamma}
	\sum_{n\mathbf{k}}
	\left(
	\frac{\partial f_{n\mathbf{k}}}
	{\partial\varepsilon_{n\mathbf{k}}}
	\right)
	\langle \psi_{n\mathbf{k}} \vert \hat{X}_{y}^{(i)} \vert \psi_{n\mathbf{k}} \rangle
	\langle \psi_{n\mathbf{k}} \vert \hat{v}_{x}\vert \psi_{n\mathbf{k}} \rangle,
\end{equation}
where $e>0$ is the elementary charge, $N_\mathbf{k}$ is the number of $\mathbf{k}$ points, $\vert \psi_{n\mathbf{k}} \rangle$ is the eigenstate of band $n$, $\varepsilon_{n\mathbf{k}}$ is the corresponding energy eigenvalue, $f_{n\mathbf{k}} $ is the Fermi--Dirac distribution function at room temperature ($k_\mathrm{B}T = 25$~meV), and $\hat{v}_{x} = \frac{1}{i\hbar} [\hat{r}_x , \hat{H}]$ is the $x$ component of the velocity operator. 
The lifetime broadening energy $\Gamma$ was set to 25~meV. 
The Brillouin-zone summation was performed on a $300\times300\times1$ $\mathbf{k}$-point mesh. The in-plane spin and orbital textures near the Fermi energy shown in Figs.~\ref{fig5}f and \ref{fig5}g were evaluated using a Gaussian energy weighting: $\mathbf{X}^{(i)} = \sum_n \exp[- (\varepsilon_{n\mathbf{k}} - \varepsilon_\mathrm{F})^2/2\Delta^2] \langle \psi_{n\mathbf{k}} \vert \hat{\mathbf{X}}^{(i)} \vert \psi_{n\mathbf{k}} \rangle $, where $\Delta = 50$~meV.

\subsection*{Broadband ferromagnetic resonance}

Field-swept FMR was measured at room temperature from 3 to 16 GHz. 
Resonance fields \(H_{\mathrm{r}}\) and half-widths at half-maximum \(\Delta H\) were obtained from derivative-Lorentzian fits. 
The in-plane Kittel relation

\begin{equation}
f=\frac{\gamma}{2\pi}
\sqrt{(\mu_0H_{\mathrm{r}})
(\mu_0H_{\mathrm{r}}+\mu_0M_{\mathrm{eff}})}
\end{equation}
was used to determine \(M_{\mathrm{eff}}\), with \(\gamma/2\pi=29.6\) GHz T\(^{-1}\). 
The Gilbert damping was obtained from

\begin{equation}
\mu_0\Delta H=\mu_0\Delta H_0+
\frac{2\pi\alpha}{\gamma}f ,
\end{equation}
where \(\Delta H_0\) is the inhomogeneous linewidth. 
These measurements were performed using a PhaseFMR-40 measurement instrument from NanOsc AB.

\subsection*{Device fabrication}

The films were patterned into ST-FMR bars and bow-tie SHNOs by electron-beam lithography using an EBPG~5200 system (Raith), followed by Ar-ion milling. 
The ST-FMR bars had a nominal width of \(4\,\mu\mathrm{m}\) and a voltage-probe separation of \(10\,\mu\mathrm{m}\). 
The SHNOs had nominal nanoconstriction widths of \(40\), \(80\), \(120\), and \(150\,\mathrm{nm}\). 
The width of the nominally \(40\,\mathrm{nm}\)-wide nanoconstriction was additionally verified by scanning electron microscopy.

Ground--signal--ground (GSG) coplanar waveguides and electrical contact pads were subsequently defined by maskless ultraviolet photolithography using an MLA~150 system (Heidelberg Instruments), followed by metal deposition and lift-off. 
The contact stack consisted of \(400\,\mathrm{nm}\) of Cu capped with \(10\,\mathrm{nm}\) of Pt to suppress Cu oxidation. 
Both layers were deposited by DC magnetron sputtering.

\subsection*{Direct-current-biased ST-FMR}
\label{Method:stfmr}

An 8-GHz radio-frequency current and a direct current from \(-5\) to \(+5\) mA were combined using a bias tee. The in-plane magnetic field was swept at
\(\varphi=68^\circ\) relative to the bar axis, and the rectified voltage was detected by lock-in amplification. Each resonance was fitted to

\begin{equation}
V_{\mathrm{mix}} =
V_{\mathrm{S}}\frac{\Delta H^2}
{(H-H_{\mathrm{r}})^2+\Delta H^2}
+V_{\mathrm{A}}\frac{\Delta H(H-H_{\mathrm{r}})}
{(H-H_{\mathrm{r}})^2+\Delta H^2}+V_0 ,
\end{equation}
where \(V_{\mathrm{S}}\) and \(V_{\mathrm{A}}\) are the symmetric and antisymmetric amplitudes. 
The damping-like response was calculated from the slope \(S_{\Delta}\) which is given as \(\mathrm{d}(\mu_0\Delta H)/\mathrm{d}I_{\mathrm{DC}}\).

Current partitioning was calculated using the sheet conductance of each
metallic layer, \(G_i=t_i/\rho_i\), and \(G_{\mathrm{tot}}=\sum_iG_i\). For both Mn/Pt/NiFe trilayer series, Pt alone was used as the nominal spin-current source for the reported efficiency and
conductivity:
\begin{equation}
G_{\mathrm{src}}=G_{\mathrm{Pt}},\qquad
\eta_{\mathrm{src}}=\frac{G_{\mathrm{Pt}}}{G_{\mathrm{tot}}},\qquad
t_{\mathrm{src}}=t_{\mathrm{Pt}},\qquad
\rho_{\mathrm{src}}=\rho_{\mathrm{Pt}},\qquad
\sigma_{\mathrm{src}}=\sigma_{\mathrm{Pt}}=\rho_{\mathrm{Pt}}^{-1}.
\end{equation}

Mn and NiFe are therefore excluded from \(G_{\mathrm{src}}\), \(t_{\mathrm{src}}\), \(\rho_{\mathrm{src}}\), and \(\sigma_{\mathrm{src}}\), but they remain in \(G_{\mathrm{tot}}\) and hence in the Pt current fraction. 
The effective damping-like torque efficiency was calculated as

\begin{equation}
\xi_{\mathrm{DL}}^{\mathrm{eff}} =
\frac{2e}{\hbar}
\frac{M_{\mathrm{s}}t_{\mathrm{F}}
(B_{\mathrm{r}}+B_{\mathrm{eff}}/2)}
{\sin\varphi}
\frac{w t_{\mathrm{src}}}{\eta_{\mathrm{src}}}
\frac{\gamma/2\pi}{f}S_{\Delta},
\end{equation}
where \(B_{\mathrm{r}}=\mu_0H_{\mathrm{r}}\),
\(B_{\mathrm{eff}}=\mu_0M_{\mathrm{eff}}\), \(t_{\mathrm{F}}=5\) nm,
\(w=4~\mu\)m, and \(\mu_0M_{\mathrm{s}}=0.90\) T. 

For Mn/NiFe, Mn alone was used as the nominal source, such that \(G_{\mathrm{src}}=G_{\mathrm{Mn}}\), \(t_{\mathrm{src}}=t_{\mathrm{Mn}}\), \(\rho_{\mathrm{src}}=\rho_{\mathrm{Mn}}\), and \(\eta_{\mathrm{src}}=G_{\mathrm{Mn}}/G_{\mathrm{tot}}\). 
In all cases, \(\xi_{\mathrm{DL}}^{\mathrm{eff}}\) is a Pt- or Mn-referenced effective stack metric and not an intrinsic spin Hall angle.

The effective damping-like torque conductivity was calculated as
\begin{equation}
\sigma_{\mathrm{DL}}^{\mathrm{eff}}=
\frac{\hbar}{2e}\xi_{\mathrm{DL}}^{\mathrm{eff}}\sigma_{\mathrm{src}}
=\frac{\hbar}{e}
\left(\frac{\xi_{\mathrm{DL}}^{\mathrm{eff}}\sigma_{\mathrm{src}}}{2}\right).
\end{equation}
Thus, when \(\sigma_{\mathrm{DL}}^{\mathrm{eff}}\) is reported in \((\hbar/e)\,\Omega^{-1}\,\mathrm{cm}^{-1}\), the displayed numeric coefficient is \(\xi_{\mathrm{DL}}^{\mathrm{eff}}\sigma_{\mathrm{src}}/2\).
For both trilayer series this means \(\sigma_{\mathrm{src}}=\sigma_{\mathrm{Pt}}\), irrespective of Mn thickness. 
This Pt-only normalization is a reporting convention; the measured torque can still contain Mn OHE, Mn/Pt OREE, Pt spin Hall and interface-transmission contributions.
Uncertainties were propagated from the regression uncertainty in \(S_{\Delta}\) and from the magnetic, geometric and current-partition parameters.
The ST-FMR measurements were performed using a PhaseFMR40-ST instrument from NanOsc AB.

\subsection*{Microwave characterization and threshold-current analysis}

The SHNOs were characterized at room temperature. A direct current, \(I_{\mathrm{DC}}\), was supplied to the device through the DC port of a bias tee, while the generated microwave signal was extracted from its RF port. 
The microwave signal was amplified using a BZRU-04001800-251050-352323 low-noise amplifier (B\&Z Technologies) and recorded with an FSV3030 signal and spectrum analyser (Rohde \& Schwarz). 
The spectra of the plots shown here for threshold currents were acquired using a resolution bandwidth (RBW) of \(10\,\mathrm{MHz}\), a video bandwidth (VBW) of \(1\,\mathrm{kHz}\), and no trace averaging.
For further characterization of the SHNOs, additional measurements were performed at an RBW of \(1\,\mathrm{MHz}\). 

Unless otherwise specified, the measurements were performed at \(\mu_0 H_{\mathrm{ext}}=-500\,\mathrm{mT}\). 
The magnetic field was applied at a polar angle of \(\theta_H=70^\circ\), measured from the film normal, and an azimuthal angle of \(\varphi_H=68^\circ\pm2^\circ\), measured from the current direction.

For visualization, each measured spectrum was normalized to a background spectrum acquired under non-oscillating conditions. The displayed spectral power relative to the local noise floor was calculated as
\begin{equation}
P_{\mathrm{rel}}(f,I_{\mathrm{DC}})
=
10\log_{10}
\left[
\frac{P(f,I_{\mathrm{DC}})}
     {P_{\mathrm{bg}}(f)}
\right],
\end{equation}
where \(P(f,I_{\mathrm{DC}})\) and \(P_{\mathrm{bg}}(f)\) denote the measured and background spectral powers, respectively. Accordingly, \(P_{\mathrm{rel}}=0\,\mathrm{dB}\) corresponds to the local noise floor.

The integrated microwave power, \(P_{\mathrm{int}}\), was obtained by integrating the background-subtracted emission peak over a frequency interval encompassing the complete peak. 
Before background subtraction and integration, all spectra were converted from decibel units to linear power units. 
Following the thermal nonlinear-auto-oscillator model~\cite{tiberkevich_microwave_2007}, the inverse integrated power in the near-threshold subcritical regime follows
\begin{equation}
\frac{1}{P_{\mathrm{int}}}
=
A\left(I_{\mathrm{th}}-I_{\mathrm{DC}}\right),
\end{equation}
where \(A\) is a proportionality constant. 
The threshold current, \(I_{\mathrm{th}}\), was therefore determined from the current-axis intercept of a linear fit to \(1/P_{\mathrm{int}}\).

For each layer composition, \(I_{\mathrm{th}}\) was determined for devices with different nominal nanoconstriction widths, \(w\), and fitted using
\begin{equation}
I_{\mathrm{th}}(w)
=
\left(\frac{\mathrm{d}I_{\mathrm{th}}}{\mathrm{d}w}\right)w
+ I_0,
\end{equation}
where \(I_0\) is the fitted intercept. 
The full-stack-normalized threshold current density was then defined as
\begin{equation}
J_{\mathrm{th,stack}}
=
\frac{1}{t_{\mathrm{stack}}}
\frac{\mathrm{d}I_{\mathrm{th}}}{\mathrm{d}w},
\end{equation}
where \(t_{\mathrm{stack}}=\sum_i t_i\) is the total thickness of all electrically conducting metallic layers in the corresponding stack. 
The insulating \(\mathrm{HfO_2}\) capping layer was excluded. 
Thus, \(J_{\mathrm{th,stack}}\) represents a geometrical current density based on the complete metallic cross-section and not the current density within an individual layer.

\bibliography{Mn_orbital}

\subsection*{Data availability}
The data supporting the findings of this study are available from the corresponding authors upon reasonable request. 

\subsection*{Code availability}
The analysis code used for fitting FMR and ST-FMR spectra and processing the microwave power spectra is available from the corresponding authors upon reasonable request.

\subsection*{Acknowledgements}

This work was supported by the Knut and Alice Wallenberg Foundation through Grant Nos. 2022.0079 (P.M.O. and J. {\AA}.) and 2023.0336 (P.M.O.).
S.G. acknowledges support from the Marie Skłodowska-Curie Postdoctoral Fellowship “MANGA” (Grant Agreement No. 101152006). 
P.M.O. acknowledges support from the EIC Pathfinder OPEN Grant No. 101129641 (OBELIX).
U.S. acknowledges support from the Marie Skłodowska-Curie Postdoctoral Fellowship “GOHE” (Grant Agreement No. 101152484). 
R.G. acknowledges financial support from the Swedish Research Council (VR) through the International Postdoc VR Grant (Grant No. 2023-06605) and from the Royal Swedish Academy of Sciences (Project No. PH2025-0043). 
We acknowledge Dr. Micha\l \,Strach for performing the GI-XRD measurements at the  Chalmers Materials Analysis Laboratory (CMAL). 
The fabrication of devices was performed at Nanofabrication laboratory MyFab at Chalmers University of Technology.
Financial support from the Swedish Research Council (VR) and the Swedish Foundation for Strategic Research (SSF) for access to ARTEMI, the Swedish National Infrastructure in Advanced Electron Microscopy (Grant Nos. 2021-00171 and RIF21-0026) is further acknowledged. 
We acknowledge the resources provided by the National Academic Infrastructure for Supercomputing in Sweden (NAISS) at NSC Linköping, partially funded by the Swedish Research Council through Grant Agreement No. 2022-06725 for enabling the calculations.

\subsection*{Author contributions}

S.G. conceived the study with J.-G.C. and J.{\AA}., prepared samples and devices, performed the measurements, analysed the data.
S.G. and J.-G.C. drafted the manuscript. 
J.-G.C., U.S., R.G., N.B. and A.K. contributed to the experiments, analysis and interpretation. 
J.-G.C. performed the SEM measurement and analysis of the SHNO devices.
D.J. and P.M.O. performed the first-principles calculations and contributed to the theory and interpretation of the results.
L.Z., A.B.Y. and E.O. performed TEM measurements and its analysis and interpretation. 
J.{\AA}. supervised the project, acquired funding and revised the manuscript. 
All authors discussed the results and reviewed the manuscript.

\subsection*{Competing interests}
The authors declare no competing interests.
\end{document}